\documentclass[a4paper,11pt]{article}
\usepackage{pos}

\title{Status of the Mu2e experiment at Fermilab}

\author*[a,\dag]{Paolo Girotti}

\affiliation[a]{INFN, Laboratori Nazionali di Frascati,\\
  Via Enrico Fermi 54, Frascati, Italy}

\emailAdd{paolo.girotti@lnf.infn.it}

\abstract{
The Mu2e experiment at Fermilab will search for the charged lepton flavor violating (CLFV), neutrinoless conversion of a negative muon into an electron in the field of an aluminum nucleus. This process is forbidden within the Standard Model and remains extremely suppressed in its minimal extensions. Any observation would be a clear sign of new physics. The signal would appear as a monoenergetic electron with an energy of 104.97~MeV, just below the muon rest mass. The Mu2e experiment aims to improve the current upper limit on this process by four orders of magnitude, targeting a single event sensitivity (SES) of $3 \times 10^{-17}$. The experiment employs three solenoids arranged in sequence to produce and transport an intense pulsed beam of negative muons. Approximately $10^{18}$ muons are expected to stop in an aluminum target over three years of data taking. The experiment is currently under construction in the experimental hall, and the detector systems are undergoing commissioning. This contribution outlines the physics motivations of Mu2e and describes the design of the experimental apparatus, with particular emphasis on the electromagnetic calorimeter, the main INFN contribution to the experiment. The current status of the construction, the detector commissioning with cosmic rays, and the plans for the first physics run are also presented.
}

\FullConference{14th International Workshop on e$^+$e$^-$ collisions from Phi to Psi 2026 (PHIPSI26)\\
8-11 June 2026\\
Pisa, Italy\\}

\note[\dag]{on behalf of the Mu2e collaboration.}

\begin{document}
\maketitle
\raggedbottom

\section{Introduction}\label{sec:intro}

\begin{figure}[!htb]
	\centering
	\includegraphics[height=0.4\linewidth]{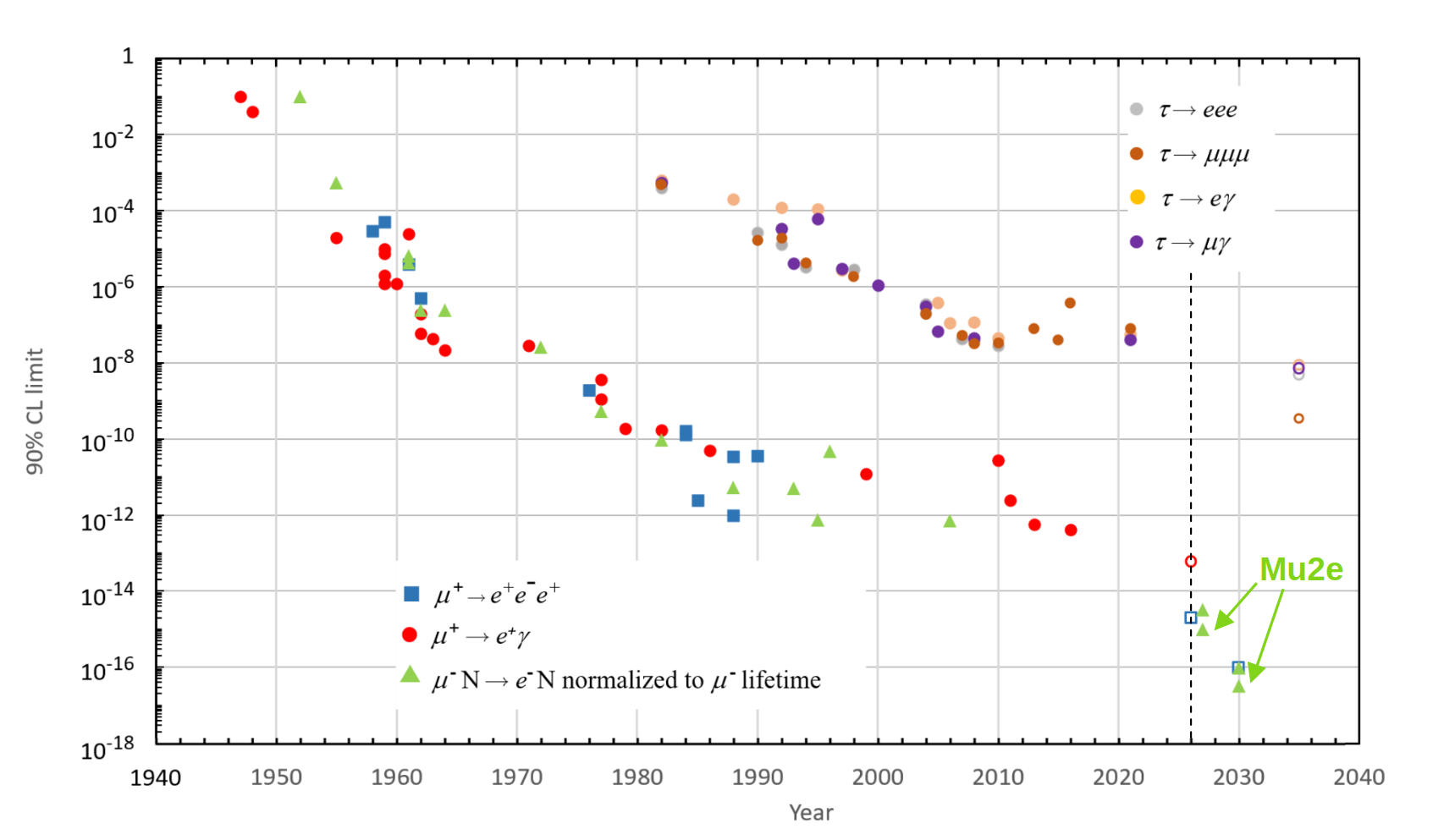}\hfill
	\caption{Left: historical progress of the CLFV searches in muon decays and muon-to-electron conversion, with the expected sensitivities of the next generation experiments; here the conversion limits are normalized to the total number of stopped muons. Figure readapted from \cite{CLFVhistory}.}
	\label{fig:clfv}
\end{figure}

Neutrino oscillations show that neutral lepton flavor is not conserved, but so far no flavor violating process has ever been observed for charged leptons. In the minimal extensions of the Standard Model (SM) considering massive neutrinos, charged lepton flavor violating (CLFV) processes such as $\mu \to e\gamma$ occur only through loops with neutrino oscillations. These processes are suppressed by the fourth power of the ratio between the neutrino masses and the $W$ boson mass:
\begin{equation}\label{eq:mueg}
	BR(\mu\to e\gamma) = \frac{3\alpha}{32\pi}\left|\sum_{j=1}^{3} U_{ej}U^*_{\mu j}\frac{m^2_{\nu_j}}{M_W^2}\right|^2 \sim \mathcal{O}(10^{-54})\,.
\end{equation}
Such a rate is far beyond the reach of any possible experiment and any observation of CLFV would be a clear signal of physics beyond the Standard Model (BSM).
Searches for CLFV in muon processes started soon after the muon was discovered, and their sensitivity has now improved by more than ten orders of magnitude (Figure~\ref{fig:clfv}). The current best limits are set by the MEG~II experiment for $\mu^+\to e^+\gamma$ \cite{MEGII}, by the SINDRUM experiment for $\mu^+\to e^+e^+e^-$ \cite{SINDRUM}, and by the SINDRUM~II experiment for the $\mu^-\to e^-$ conversion \cite{SINDRUMII}.

\section{Muon to electron conversion}\label{sec:mue}

The Mu2e experiment will search for the coherent, neutrinoless conversion of a muon into an electron in the field of an aluminum nucleus. The measured quantity is the conversion rate normalized to the rate of ordinary muon capture on the same nucleus:
\begin{equation}\label{eq:Rmue}
	R_{\mu e} = \frac{\Gamma\left(\mu^- + N(Z,A) \to e^- + N(Z,A)\right)}{\Gamma\left(\mu^- + N(Z,A) \to \nu_\mu + N(Z-1,A)\right)}\,.
\end{equation}
Negative muons stopped in the aluminum target are quickly captured in atomic orbits and quickly cascade down to the 1S ground state, where they have a lifetime of 864~ns. About 61\% of the bound muons are captured by the nucleus, while the remaining 39\% decay in orbit. If a coherent $\mu^-\rightarrow e^-$ conversion occurs, the nucleus recoils as a whole, and the signal is a single monoenergetic electron with energy
\begin{equation}
	E_e = m_\mu c^2 - E_{b} - E_{\rm recoil} = 104.97\text{ MeV}\,,
\end{equation}
where $E_b$ is the binding energy of the muonic atom and $E_{\rm recoil}$ is the energy absorbed by the recoil of the nucleus. The very clean signature of the conversion electron allows for an experiment to reach a very high sensitivity with little to no background.
The current best limit on muon-to-electron conversion is set by the SINDRUM~II experiment at PSI on gold: $R_{\mu e} < 7\times10^{-13}$ at 90\% confidence level (CL) \cite{SINDRUMII}. The Mu2e experiment at Fermilab aims to improve this limit by four orders of magnitude with an Aluminum target, with a single event sensitivity (SES) of $3\times10^{-17}$ and an expected limit of $R_{\mu e} < 8.4\times10^{-17}$ (90\% CL). This requires about $10^{18}$ stopped muons and less than one expected background event \cite{TDR, Bernstein}.

\section{The Mu2e experiment}\label{sec:concept}

\begin{figure}[!htb]
	\centering
	\includegraphics[width=\linewidth]{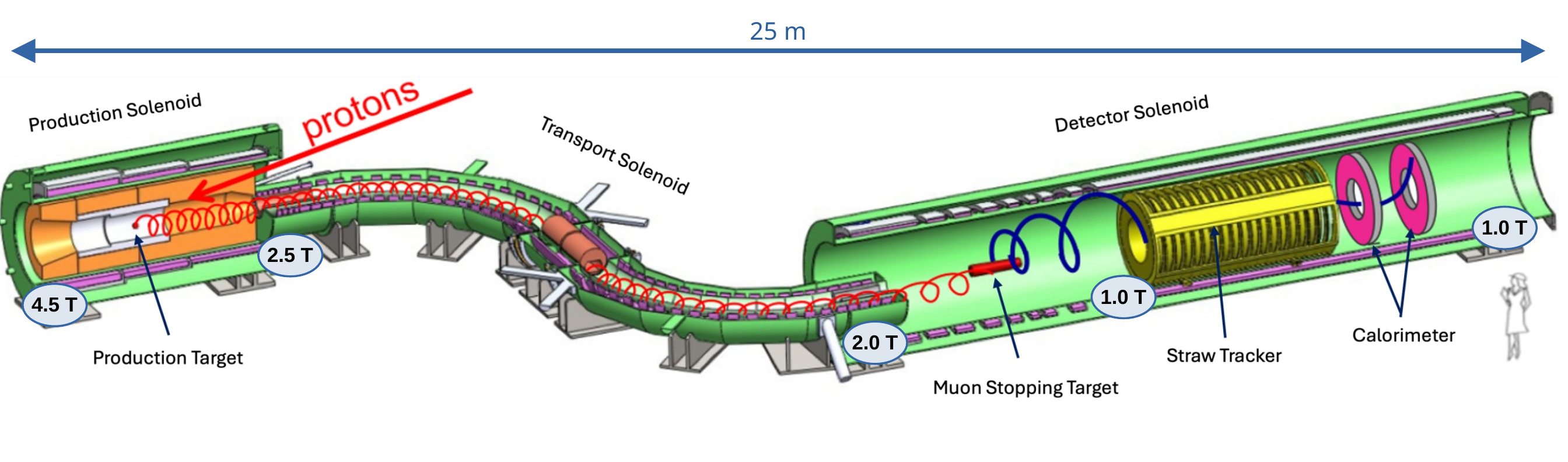}
	\caption{Layout of the Mu2e experiment, with the Production Solenoid (left), the Transport Solenoid (center), and the Detector Solenoid (right). The values of the magnetic field at different positions are indicated. Figure adapted from \cite{TDR}.}
	\label{fig:layout}
\end{figure}

The Mu2e experiment is located at the Fermilab Muon Campus and is served by the Fermilab accelerator complex. Bunches of 8~GeV protons are resonantly extracted from the Delivery Ring every 1695~ns. Every bunch contains about $4\times10^{7}$ protons and is sent to the experiment to produce the world's most intense muon beam, with ($10^{10}$ $\mu^-$/s) \cite{Bernstein}.
The Mu2e apparatus (Figure~\ref{fig:layout}) consists of a sequence of three superconducting solenoids, about 25~m long in total. The protons hit an Inconel target inside the Production Solenoid (PS), where pions and muons are produced and directed by a strong magnetic gradient (from 4.6~T to 2.5~T) toward the Transport Solenoid (TS). The TS is an S-shaped magnet that selects low-momentum negative muons and transports them toward the Detector Solenoid (DS) with a low magnetic gradient from 2.5~T to 2.0~T. The transport allows most pions to decay along the way. In the DS, the muons hit an aluminum target where they stop and then either decay or undergo nuclear capture. A magnetic gradient from 2.0~T to 1.0~T conveys the emitted electrons toward the detector train. First, a low-mass straw-tube tracker precisely measures the electron momentum with a precision of 200~keV/$c$, and then two annular electromagnetic calorimeters measure the electron energy while providing particle identification. Both detectors have a round hole in the center to let low-momentum particles go through and suppress radiation damage. The magnetic field is uniform along the two detectors. A Cosmic Ray Veto (CRV) surrounds the DS and part of the TS to tag and reject cosmic muons.

\subsection{Backgrounds}\label{sec:bkg}

The goal sensitivity of $\mathcal{O}(10^{-17})$ requires that there is less than one expected background event over the full data taking. There are three classes of background that drive the design of the experiment.

\paragraph{Decay in orbit (DIO).} For free muons, the energy spectrum of decay electrons ranges up to half the muon mass (52.8 MeV). However, when bound in atomic orbitals, the spectrum is modified by the Coulomb interaction with the nucleus and extends up to the conversion energy $E_e$, falling as $(E-E_e)^5$ near the endpoint \cite{Czarnecki}. This irreducible background drives the performance of the tracker with a momentum resolution better than 200~keV/$c$.

\begin{figure}[!htb]
	\centering
	\includegraphics[width=0.7\linewidth]{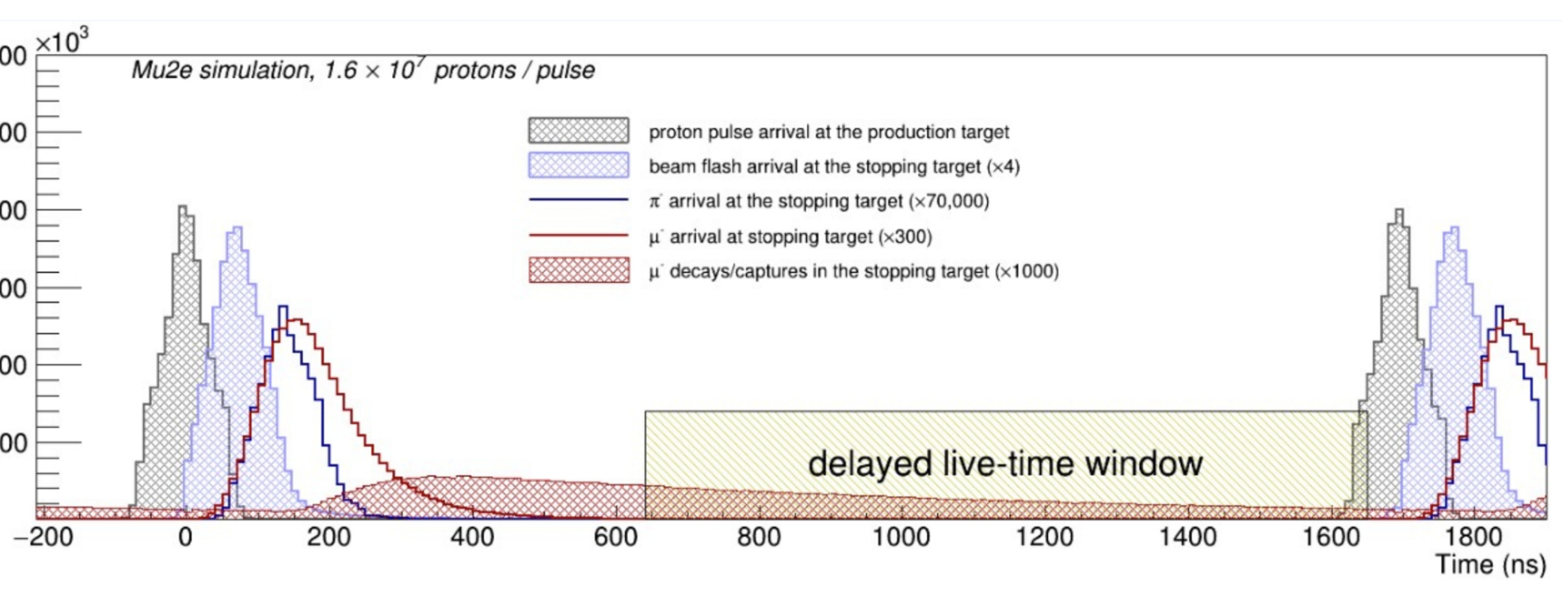}
	\caption{Simulated arrival times of protons at the production target and of the beam flash, pions and muons at the stopping target, with the muon decays and captures in the target and the delayed live-time window. Figure taken from \cite{Sensitivity}.}
	\label{fig:beam}
\end{figure}

\paragraph{Prompt backgrounds.} The flash of particles produced by the interaction between the proton bunch and the production target can generate signal-like electrons. In particular, pions can undergo Radiative Pion Capture (RPC), $\pi^-N\to\gamma N^*$, followed by photon conversion. The pion lifetime of 26~ns is much shorter than the muonic aluminum lifetime of 864~ns and these backgrounds can be suppressed by restricting the live-time window to start about 700~ns after the proton pulse (Figure~\ref{fig:beam}).
A requirement driven by these prompt backgrounds is that no protons hit the target between two bunches and that the extinction (defined as the ratio of the number of protons between bunches to the number of protons per bunch) is below $10^{-10}$. This is obtained partially from the bunch formation in the Recycler ($\sim 10^{-5}$) and from sweeping AC magnets ($10^{-5}$--$10^{-6}$). Slow antiprotons, which could annihilate in the stopping target at late times, are stopped by a thin absorber window at the center of the TS.

\paragraph{Cosmic rays.} Cosmic ray muons interacting in the target and detector region can produce signal-like electrons, about one per day without an active veto. This background is suppressed by the CRV, with an efficiency better than 99.99\%, and by the particle identification of the tracker and calorimeter.

\section{Status of the solenoids and of the stopping target}\label{sec:solenoids}

At the time of writing, all three solenoids are in the Mu2e experimental hall and are being commissioned.\\

\begin{figure}[!htb]
	\centering
	\includegraphics[height=0.3\linewidth]{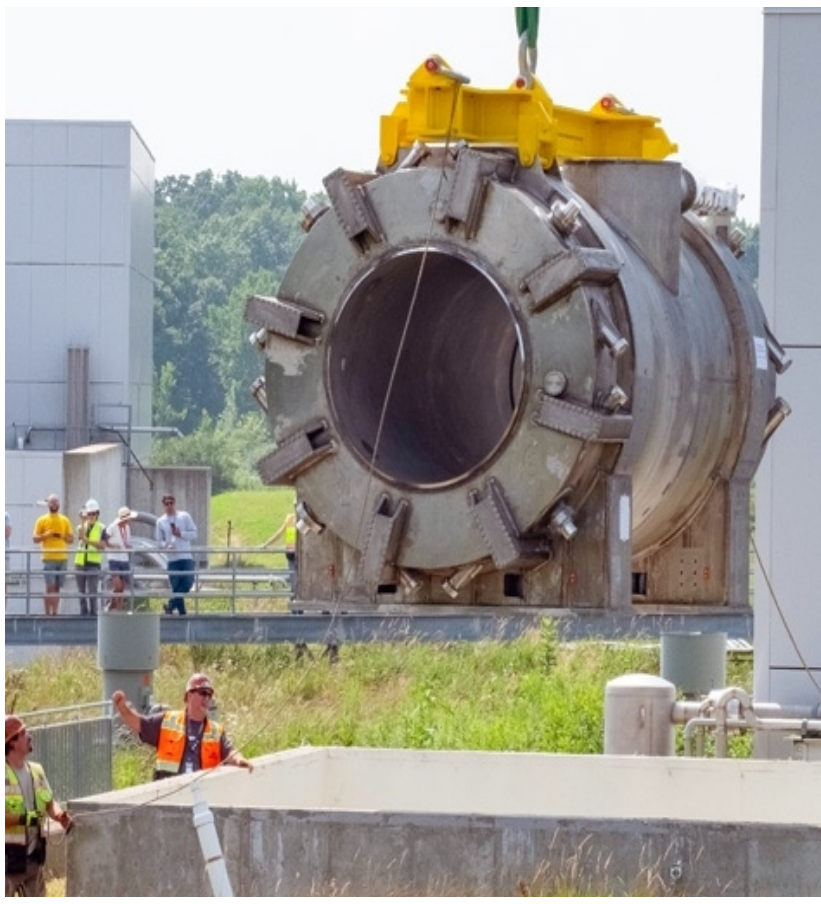}\hfill
	\includegraphics[height=0.3\linewidth]{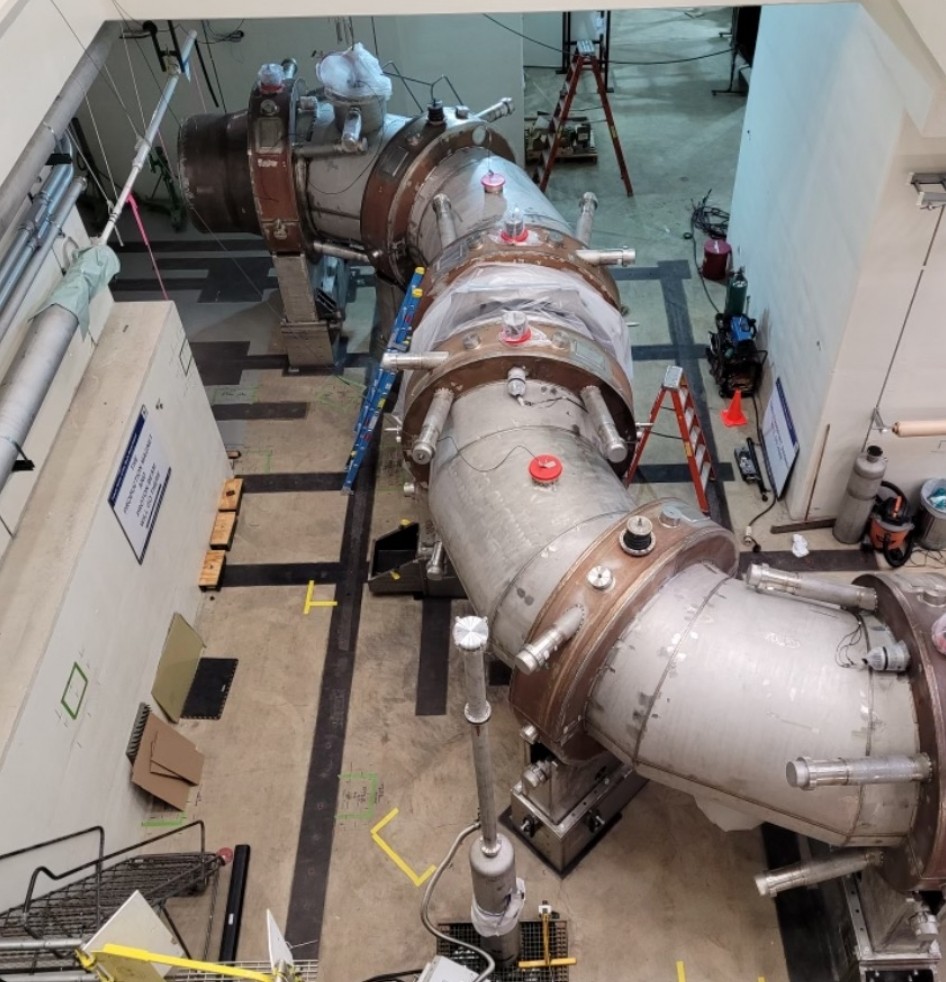}\hfill
	\includegraphics[height=0.3\linewidth]{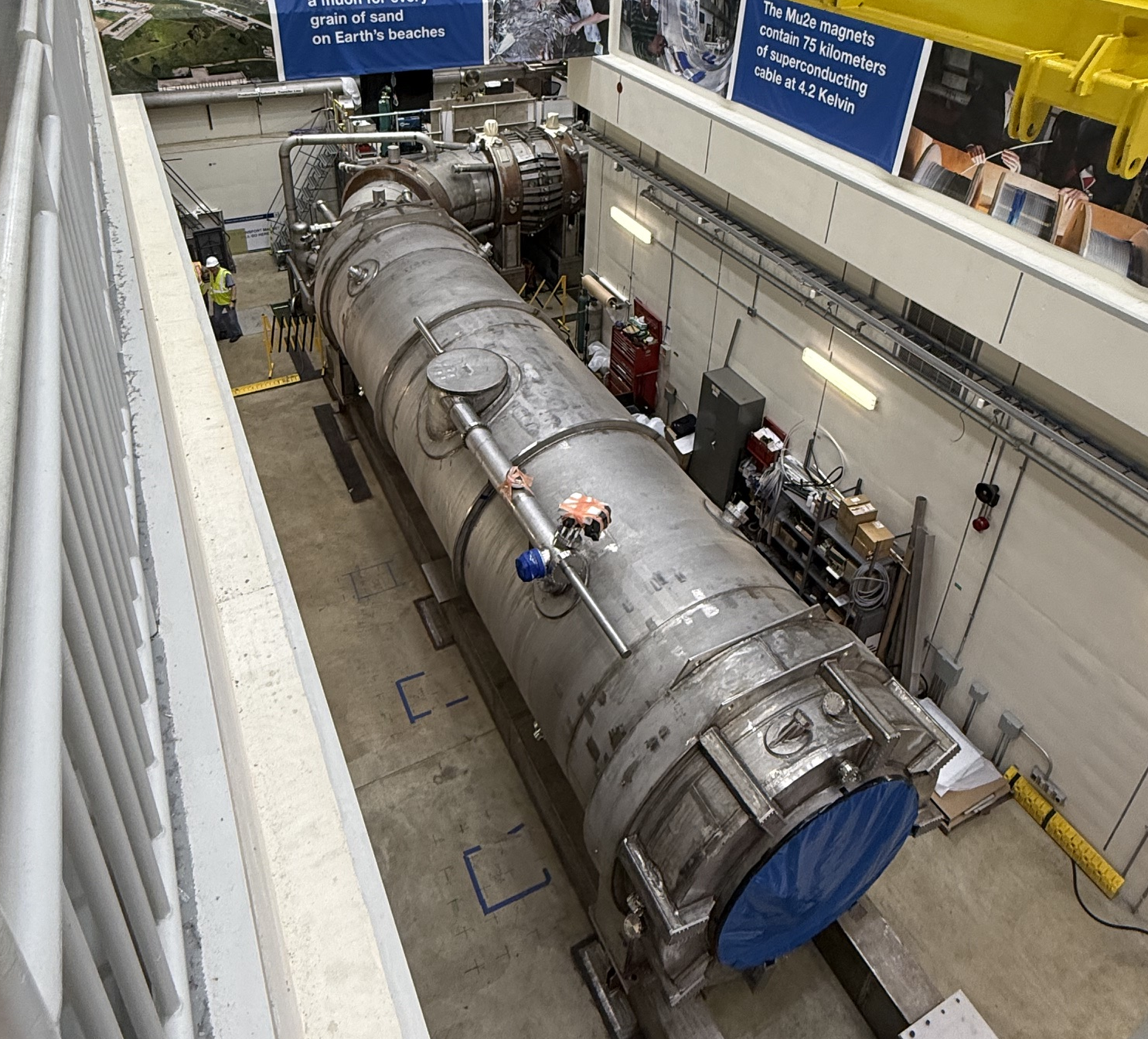}
	\caption{Left: the Production Solenoid being lowered into the Mu2e experimental hall. Center: the Transport Solenoid installed in the Mu2e hall. Right: the Detector Solenoid in place in the Mu2e hall.}
	\label{fig:solenoids}
\end{figure}

\textbf{Production Solenoid.} The production target inside the PS is made of Inconel and must withstand $6\times10^{12}$ protons per second, corresponding to a 7.3~kW beam. Because of radiation damage, the target is expected to last about one year, and it can be replaced with a remote robotic system. The PS was delivered to Fermilab in late June 2025 and lowered into its position in the hall in early August 2025 (Figure~\ref{fig:solenoids}, left). Its cryogenic transfer line is complete, and the first cooldown is scheduled for the end of 2026.\\

\textbf{Transport Solenoid.} The field of the TS decreases slowly along its length to avoid trapping particles. Its S-shape removes the line of sight between the production target and the detectors, so that neutral particles and high-energy photons cannot reach them. Rotating collimators at the center of the S select the charge sign and the momentum of the muons, using the vertical drift of charged particles in the curved sections. The TS was delivered in early 2024 and is fully installed and aligned to the PS in the Mu2e hall (Figure~\ref{fig:solenoids}, center). The cryogenic connections are in progress, with the cooldown planned for early 2027.\\

\textbf{Detector Solenoid.} The DS hosts the muon stopping target, the tracker and the calorimeter. The DS was delivered to Fermilab at the end of September 2026 (Figure~\ref{fig:solenoids}, right). About 14 months are needed for its installation, commissioning, cooldown and power-up before data taking with beam can start.\\

\textbf{Muon stopping target.} The muon stopping target consists of 37 aluminum foils, each 105~$\mu$m thick, mounted along the beam axis. Thin, separated foils reduce the energy lost by the conversion electrons leaving the target, which would otherwise degrade the momentum resolution.

\section{The Mu2e detectors}\label{sec:detectors}

The tracker, the calorimeter, and the muon beam stop are mounted on a common rail system that allows them to be moved as a train in and out of the DS. The detector train currently sits in its extracted position in the Mu2e hall and it will be inserted into the DS in autumn 2027 as part of the Run-1 preparations (see Section \ref{sec:run1}). Once inserted, the detectors and their electronics will operate in a vacuum ($10^{-4}$~Torr) and inside the 1~T DS magnetic field.

\subsection{Straw tracker}\label{sec:tracker}

\begin{figure}[!htb]
	\centering
	\includegraphics[height=0.25\linewidth]{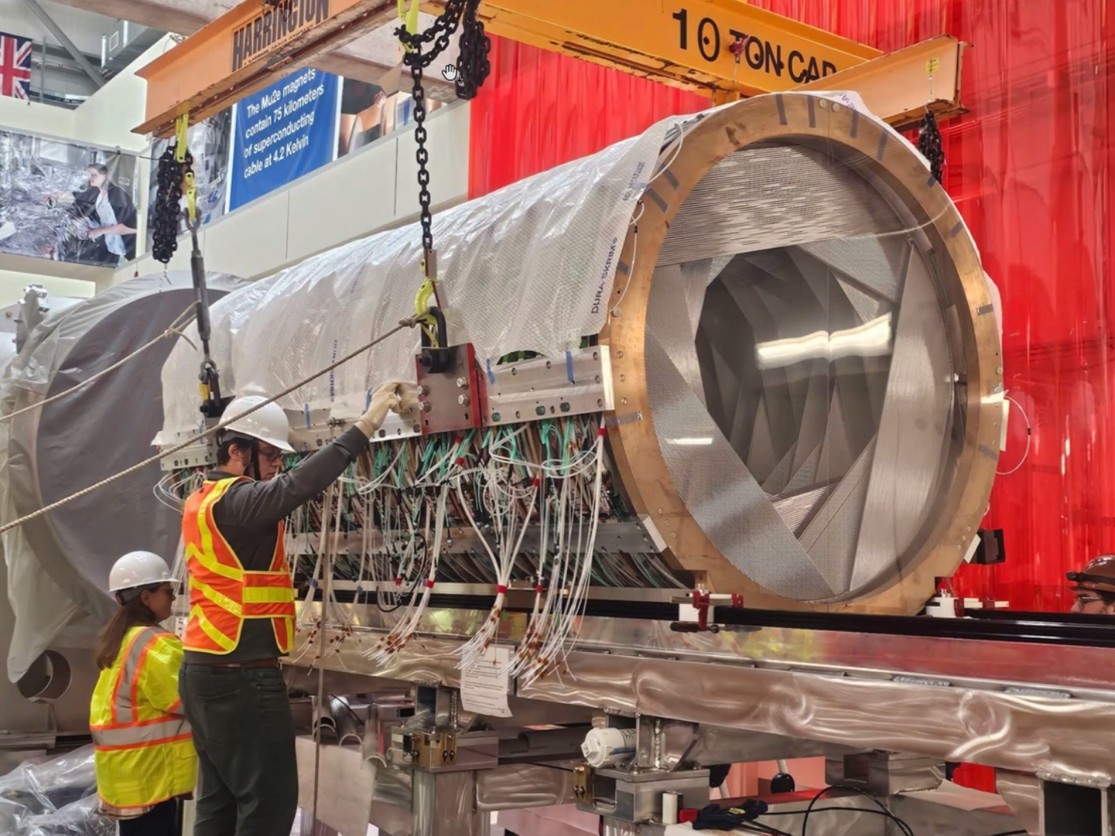}\hspace{1cm}
	\includegraphics[height=0.25\linewidth]{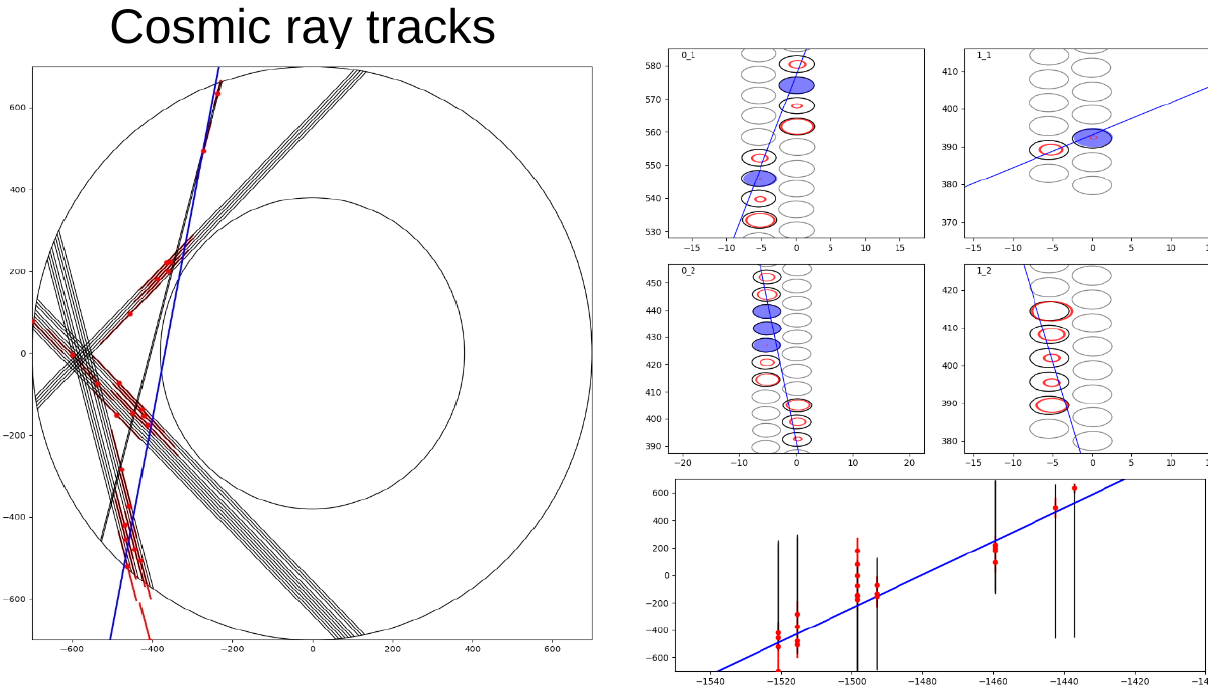}
	\caption{Left: installation of the straw tracker in the Mu2e hall. Right: cosmic ray tracks reconstructed in the tracker during commissioning.}
	\label{fig:tracker}
\end{figure}

The tracker \cite{Tracker} measures the momentum of the emitted electrons. It is a low-mass straw tube detector with an annular geometry: the empty central region, with a radius of 38~cm, lets most DIO electrons and beam particles to pass through without hitting the detector. The tracker consists of 18 stations of two planes each, for a total of 36 planes and 20\,736 straws. Each straw is made of 15~$\mu$m thick aluminized Mylar, has a diameter of 5~mm, and contains a 25~$\mu$m gold-plated tungsten sense wire. The straws are filled with an Ar:CO$_2$ (80:20) gas mixture. The tracker was installed in the Mu2e hall in November 2025 and is currently being commissioned with cosmic ray data (Figure~\ref{fig:tracker}).

\subsection{Electromagnetic calorimeter}\label{sec:calo}

The electromagnetic calorimeter \cite{CaloTDR, Calo2024}, the main INFN contribution to Mu2e, complements the tracker in three ways: it provides particle identification, it measures timing and position to seed the track finding, and it gives a standalone trigger. For 100~MeV electrons, it must provide an energy resolution better than 10\%, a time resolution better than 500~ps, and a $\mu/e$ rejection factor above 200 at 95\% electron efficiency. The rejection is needed against cosmic ray muons with a momentum similar to the conversion electrons, which deposit only about 40~MeV in the crystals. The calorimeter must keep this performance for the whole lifetime of the experiment, with up to about 100~krad of ionizing dose and $10^{12}$~n$_{\rm 1MeV}$/cm$^2$ in the hottest region.\\

\begin{figure}[!htb]
	\centering
	\includegraphics[height=0.22\linewidth]{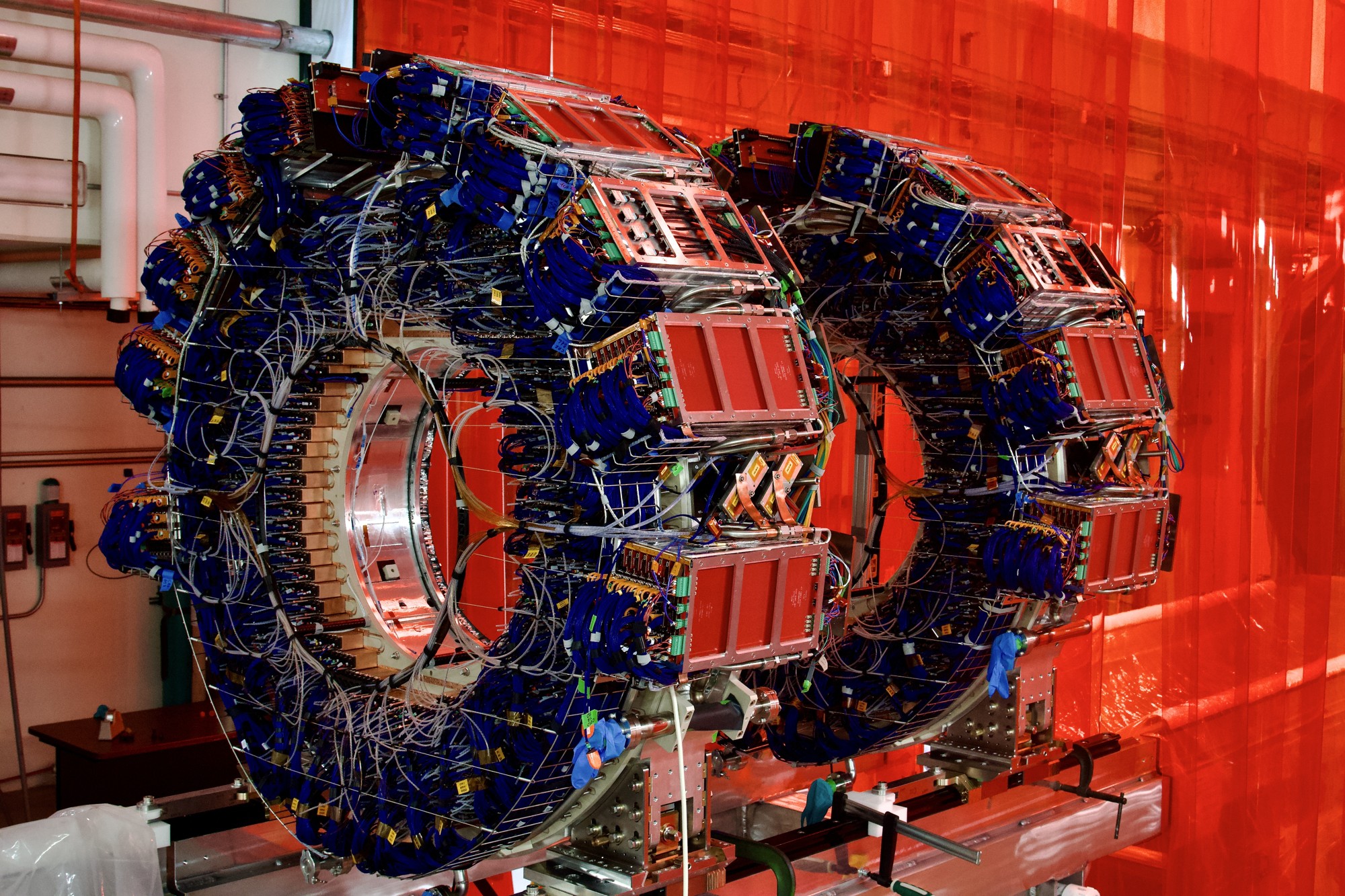}\hfill
	\includegraphics[height=0.22\linewidth]{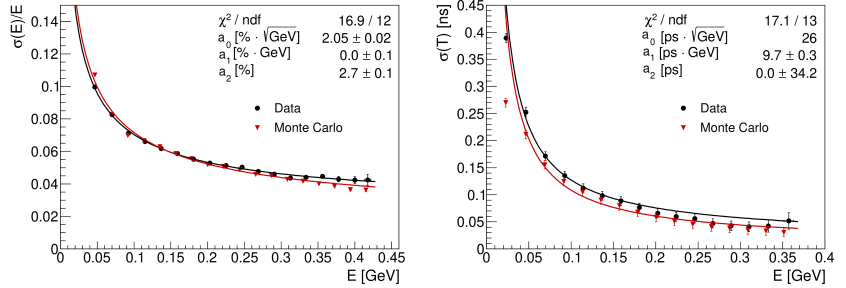}
	\caption{Left: the two disks of the Mu2e calorimeter. Center and right: energy and time resolution as a function of the deposited energy, measured with cosmic rays in the Mu2e hall (black) and compared with the simulation (red). Figures readapted from \cite{CALOR}.}
	\label{fig:calo}
\end{figure}

\paragraph{Design.} The calorimeter consists of two annular disks with inner and outer radii of 35 and 66~cm (Figure~\ref{fig:calo}, left). The central hole keeps the crystals away from the beam flash and the highest radiation area, which are concentrated at small radius. Each disk consists of 674 undoped CsI crystals of $34\times34\times200$~mm$^3$ wrapped with 150~$\mu$m of Tyvek. The length of about 10 radiation lengths is sufficient to contain most of the electromagnetic shower since conversion electrons hit the disk face at a typical angle of $50^\circ$. Each crystal is read out by two custom UV-extended Hamamatsu SiPMs coupled through a vacuum gap to avoid thermal transmission with the crystal \cite{CaloSiPM}. Each SiPM-pair unit also holds a fiber for the laser calibration. The 2696 channels are controlled by a mezzanine board and read out by a DiRAC digitizer, which samples the signals at 200~Msps with 12-bit resolution \cite{DIRAC}. The two SiPMs of each crystal are connected to different digitizer boards and power supplies, so that a single failure never removes a whole crystal. Both the digitizer electronics and the SiPMs are liquid cooled.\\

\paragraph{Calibration.} Three complementary systems are used. A pulsed 532~nm laser, located in the DAQ room, sends light through optical fibers to 8 distribution spheres mounted on the calorimeter, which then illuminate all the crystals via fiber bundles. The spheres are equipped with pair of photosensors for normalization purposes. The laser system is deployed to measure gain variations with a precision of up to 0.5\% and channel time offsets with a precision of about 100~ps. A radioactive source system circulates Fluorinert activated by a deuterium-tritium neutron generator in thin pipes in front of the disks. The decay chain $^{19}$F$(n,\alpha)^{16}$N$\to{}^{16}$O$^*$ produces 6.13~MeV photons, which set the absolute energy scale of each crystal at the percent level with about ten minutes of data. Finally, cosmic ray muons, which deposit about 20~MeV in each crossed crystal, are used to equalize the energy response and to align the channels in time.\\

\paragraph{Status and performance.} The calorimeter was assembled in a clean room at the Fermilab SiDet facility, where the full readout chain was commissioned half a disk at a time with the laser and cosmic rays. The fully assembled disks were then moved to the Mu2e hall in September 2025 and fully commissioned in May 2026. The channels are calibrated in energy and time using cosmic rays reaching a channel-to-channel spread of 1\% in energy, and 27~ps in time \cite{CaloPoster}, in good agreement with the simulation (Figure~\ref{fig:calo}). At about 100~MeV, the achieved performance corresponds to an energy resolution of about 7\% and a time resolution of about 130~ps, well within the requirements. The commissioning of the radioactive source is expected in early 2027.\\

\paragraph{CAPHRI.} Four CsI crystals on the outer edge of the upstream disk are replaced by LYSO crystals, which have a light yield about 20 times higher. This system, named Calorimeter Precise High-Resolution Intensity detector (CAPHRI) \cite{CAPHRIPoster}, measures the 1.8~MeV gamma emission line of the $^{27}$Al($\mu^-$,$\nu$n$\gamma$)$^{26}$Mg nuclear muon capture in aluminum. This detector provides a fast, independent measurement of the muon stopping rate for normalization and for feedback to the accelerator, with a 3\% statistical precision for each 1.4~s injection cycle at full beam intensity. CAPHRI is installed and is now being commissioned by operating the SiPMs at reduced bias voltage to measure cosmic rays and at nominal voltage to measure the self-emission of the $^{176}$Lu isotope.

\subsection{Cosmic Ray Veto}\label{sec:crv}

The CRV \cite{CRV} covers the DS and the downstream half of the TS, for a total area of about 300~m$^2$. It is made of 83 modules, each consisting of four layers of extruded polystyrene scintillator counters separated by aluminum absorbers. Each counter has two embedded wavelength-shifting fibers read out at both ends by SiPMs. A cosmic ray muon is vetoed when at least three of the four layers have hits in coincidence. The overall veto efficiency exceeds 99.99\%. All CRV modules have been built. Eight modules were installed above the detector train in October 2025 for the cosmic ray runs and are fully operational.

\subsection{Beam monitoring detectors}\label{sec:monitors}

\paragraph{Stopping Target Monitor.} The STM counts the muons stopped and captured in the aluminum target, which gives the absolute normalization of $R_{\mu e}$. It consists of a high-purity germanium (HPGe) detector for high-precision measurements and a LaBr$_3$ scintillator for high-rate measurements, both located 34~m downstream of the stopping target. The system measures three normalization signals: the 347~keV 2p$\to$1s X-ray line of muonic aluminum, the 844~keV delayed gamma from decay of $^{27}$Mg atoms produced by the nuclear muon capture, with a long lifetime of $\tau$ = 13.7 min, and the 1809~keV gamma from nuclear muon captures. A 10\% absolute precision is expected in a few minutes of data taking. The system is being commissioned in the hall.\\

\paragraph{Extinction monitors.} Two independent systems verify the proton extinction. The downstream extinction monitor is located behind the proton beam dump, where two collimators and a dipole magnet select $\sim$4~GeV/$c$ protons and pions scattered by the production target. These particles are tracked with eight planes of ATLAS IBL silicon pixel sensors with FE-I4b readout, with scintillators providing the trigger, and the average extinction is measured over about eight hours to verify the $10^{-10}$ requirement. The civil construction for this monitor is complete. The upstream monitor, a Cherenkov counter at the end of the M4 beam line, measures the single-pulse extinction from the Recycler by looking at off-axis counts before the AC sweeping dipoles. It took its first data in 2025.

\section{Commissioning}\label{sec:commissioning}

\begin{figure}[!htb]
	\centering
	\includegraphics[height=0.25\linewidth]{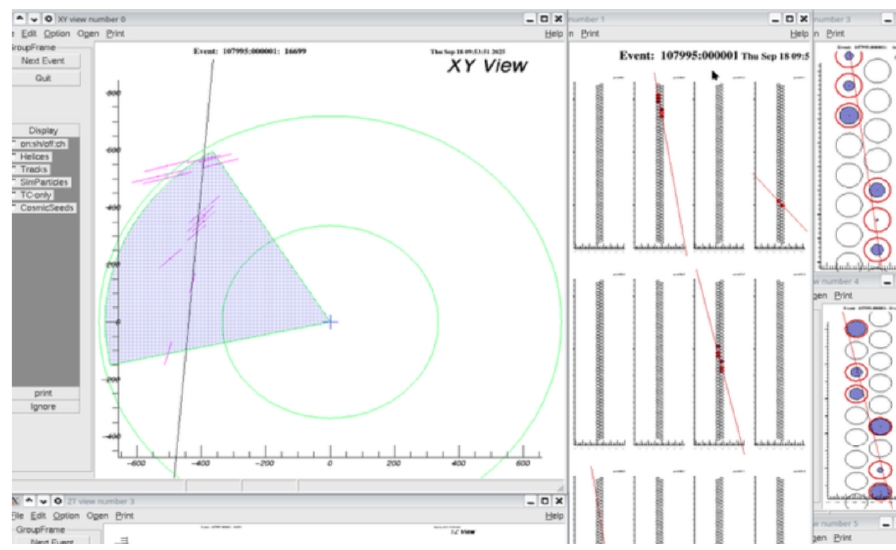}\hfill
	\includegraphics[height=0.25\linewidth]{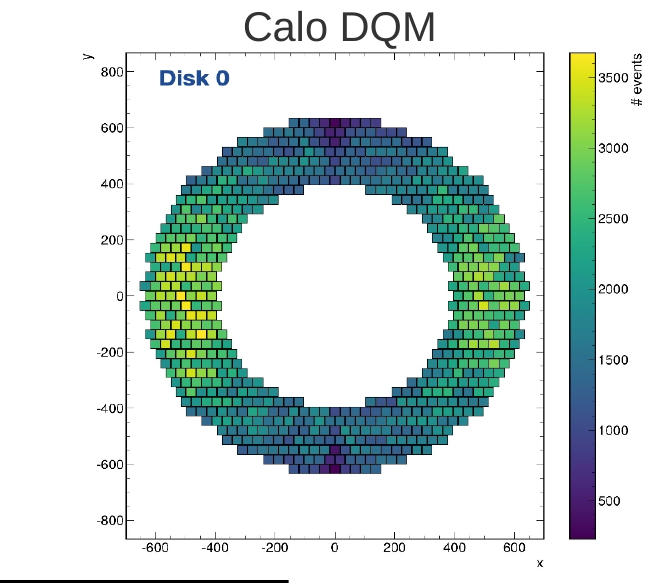}\hfill
	\includegraphics[height=0.25\linewidth]{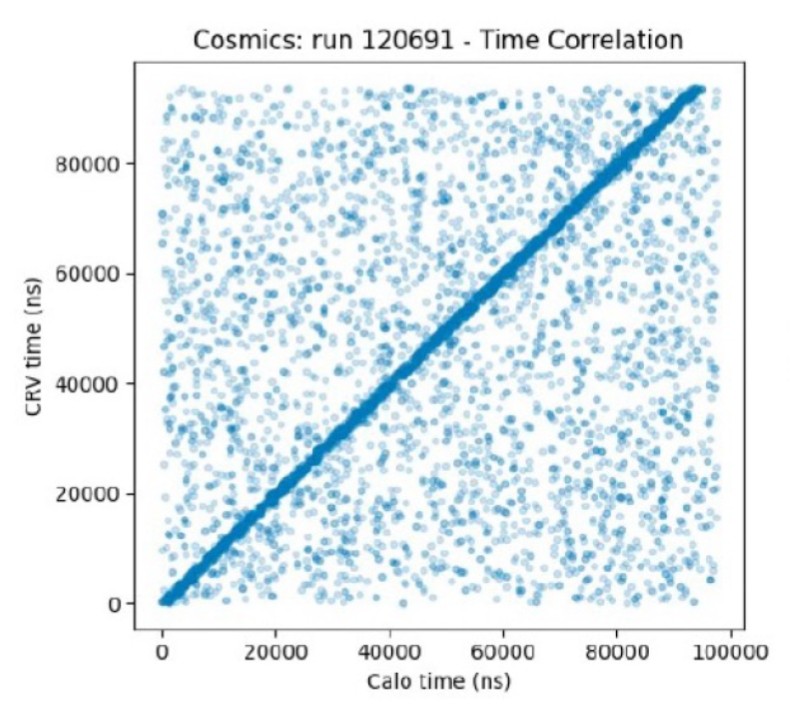}
	\caption{Examples of commissioning data. Left: tracker event display. Center: occupancy of the first calorimeter disk in a cosmic ray run, from the DQM. Right: time correlation between CRV and calorimeter hits.}
	\label{fig:commissioning}
\end{figure}

All the detectors are being commissioned in the Mu2e hall with cosmic rays, which are used to test the data acquisition (DAQ), slow controls, data quality monitoring (DQM), calibration and reconstruction. In periodic integrated runs, several detectors take data together with common DAQ, operated by experts and shifters in the control room. The first combined run of the tracker, the calorimeter, and the CRV took place in August 2026. Figure~\ref{fig:commissioning} shows examples of the commissioning data. In October 2026, the first cosmic ray test with all the detectors running together was successfully performed. The next step is a cosmic ray run entirely operated by shifters, to measure the operational readiness of the experiment and the uptime efficiency of the DAQ.

\section{Run-1 plan and conclusions}\label{sec:run1}

In summary, the construction of the Mu2e experiment is progressing on all fronts. All the solenoids are in the experimental hall, ready for installation or first cooldown. All detectors are installed and took cosmic ray data together for the first time.
The first Mu2e physics run, Run-1A, is scheduled to start in late 2027, before the long shutdown of the Fermilab accelerator complex planned for the installation of PIP-II. With about one month of data taking at a beam power of 3.8~kW, the Run-1A goal is to reach a 90\% CL upper limit of $R_{\mu e}<2.5\times10^{-14}$, about 30 times better than SINDRUM~II. Data taking will resume after the PIP-II shutdown, to reach the full design sensitivity \cite{Sensitivity}.

\section*{Acknowledgements}

This work was supported by the US Department of Energy; the Istituto Nazionale di Fisica Nucleare, Italy; the Science and Technology Facilities Council, UK; the Royal Society, UK; the Leverhulme Trust, UK; the Ministry of Education and Science, Russian Federation; the National Science Foundation, USA; the National Science Foundation, China; the Helmholtz Association, Germany; the Julian Schwinger Foundation, USA; the EU Horizon 2020 Research and Innovation Program under the Marie Sk\l{}odowska-Curie Grant Agreement Nos.\ 858199, 101003460, 101006726 and 101230211; and the Horizon Europe Research and Innovation Program under the Marie Sk\l{}odowska-Curie Grant Agreement No.\ 101234557. This document was prepared by members of the Mu2e Collaboration using the resources of the Fermi National Accelerator Laboratory (Fermilab), a U.S.\ Department of Energy, Office of Science, Office of High Energy and Nuclear Physics HEP User Facility. Fermilab is managed by FermiForward Discovery Group, LLC, acting under Contract No.\ 89243024CSC000002.

\end{document}